\documentclass[5p,times,number]{elsarticle}
\biboptions{sort&compress}
\usepackage{booktabs,amsmath,amssymb,tabularx,graphicx,xcolor,adjustbox}
\usepackage[hyphens]{url}
\usepackage[hidelinks]{hyperref}
\newcommand{\NoDeg}{No-Deg}
\newcommand{\Bal}{Balanced}
\newcommand{\LifeOpt}{Lifetime-Opt}
\journal{Applied Energy}
\begin{document}
\begin{frontmatter}
\title{Distilling Electrochemical Battery Aging into Interpretable SOH Equation for Degradation-Aware Energy Management}
\author[1]{Dafang Zhao\corref{cor1}}
\ead{zhao.dafang@ist.osaka-u.ac.jp}
\author[2]{Yang Deng}
\author[1]{Ittetsu Taniguchi}
\cortext[cor1]{Corresponding author}
\affiliation[1]{organization={The University of Osaka},country={Japan}}
\affiliation[2]{organization={Saint Francis University},country={Hong Kong, China}}

\begin{abstract}
Degradation-aware scheduling of building batteries needs an aging model that remains accurate for long-term operation, is physically admissible, and is cheap enough to sit inside second-resolution nonlinear optimization. Electrochemical models meet the first two requirements but not the third, whereas throughput, rainflow and neural surrogates trade physical structure for tractability. We calibrate a single-particle model with electrolyte (SPMe) on yearly battery aging dataset, selecting ethylene-carbonate (EC) reaction-limited solid-electrolyte-interphase growth and stress-driven active-material loss, and distil it by physics-informed symbolic regression (PIML-SR) into a four-parameter SOH equation driven by elapsed time, cumulative SOC$^2$ and cumulative C-rate$^2$.
The frozen equation passes four physics gates and, run fully open loop over the 47,908-point real battery aging trajectory, reaches an SOH RMSE of 1.30\%, against 9.15 and 5.55\% for LSTM and Transformer surrogates. Embedded in a two-layer (24~h/15~min and 15~min/1~s) building energy management system with weekly battery-management feedback, it lowers physical SOH loss by 0.71 percentage points (21.0\% relative) against a throughput-penalty controller at a matched 30-day bill. Over a 365-day simulation under a dynamic tariff indexed to 30-min wholesale spot prices, the Lifetime-Opt strategy reduces SOH loss from 15.28 to 12.26\% for a 9.97\% higher bill.
\end{abstract}

\end{frontmatter}

\section{Introduction}
\label{sec:intro}

Rooftop photovoltaic (PV) generation is turning buildings from passive consumers into active participants in the power system. Behind-the-meter batteries let buildings shift PV surplus into evening demand, respond to time-varying prices and supply heating, ventilation and air conditioning (HVAC) loads~\cite{Cai2019,Watari2021,Zhao2023}. A building energy management system (EMS) coordinates these resources, deciding at every re-planning step when the battery charges, discharges or rests, and multi-timescale designs let the same EMS plan against day-ahead prices while tracking second-scale PV fluctuations~\cite{Watari2021}.

Every scheduling decision, however, also writes an aging history into the cell. How long the battery rests at high state of charge (SOC) and how hard it is cycled are both set by the EMS, and both drive degradation through distinct electrochemical routes: loss of lithium inventory (LLI) through solid-electrolyte-interphase (SEI) growth, and loss of active material (LAM) through particle stress~\cite{Edge2021,OKane2022}. Battery wear is therefore an operating cost that the scheduler itself controls~\cite{Cai2019,Collath2023}. Aging-aware operation has been shown to raise the lifetime profitability of stationary storage~\cite{Collath2023}, which makes the choice of aging model an economic rather than a purely numerical question.

Representing that cost inside an optimizer is the bottleneck, and the four model classes used in degradation-aware scheduling each fail one requirement. Porous-electrode models resolve SEI growth and LAM from transport and reaction physics~\cite{Sulzer2021,Chen2020,OKane2022}, but a building EMS that re-plans every 15~min and tracks power every second cannot call such a model inside each gradient evaluation. Practical controllers therefore fall back on proxies. Linear throughput penalties are smooth but blind to SOC residence, which dominates calendar aging in buildings where batteries spend most of their time at rest. Rainflow counting captures cycle depth but is non-smooth and is evaluated after the fact rather than inside a gradient-based solver. Data-driven predictors learn rich degradation features~\cite{Severson2019,Wang2024}, yet sequence models offer no guarantee that predicted capacity is monotone in time, and their behaviour far outside the training horizon is not constrained by physics.

Symbolic regression (SR) offers a route between these extremes: it returns closed-form expressions whose dependencies can be inspected and differentiated analytically~\cite{Cranmer2020,Cranmer2023}, and physical constraints can steer the search toward admissible models~\cite{Reinbold2021}. Our conference work~\cite{ZhaoICAE2026,Mitsunaga2026} showed that a PySR surrogate of a PyBaMM degradation model could enter a multi-timescale residential scheduler. That study left four questions open. Its electrochemical reference was not calibrated against measured aging. Its surrogate was fitted to single trajectories in which elapsed time and throughput were collinear, so it could not attribute loss to rest or to cycling. It was not benchmarked against neural, semi-empirical, rainflow or equivalent-circuit alternatives. And a 10-day simulation could not establish whether the predicted SOH savings survive a full year of seasonal operation or repay their electricity cost.

The specific gap is therefore a surrogate that inherits measured electrochemical behaviour, stays monotone and anchored at beginning of life (BoL) by construction, extrapolates over the cell's service horizon, and is cheap enough to embed in both layers of a hierarchical EMS---together with evidence that the resulting dispatch saves money once electricity and battery wear are counted together. This paper extends the conference version into that evidence chain. Its contributions are as follows.
\begin{enumerate}
\item \textbf{Experimentally calibrated mechanism selection.} We calibrate an SPMe with EC-reaction-limited SEI growth and stress-driven LAM on LG M50T battery~\cite{KirkaldyData2024} and document quantitative failure evidence for seven excluded mechanism options (Section~\ref{sec:calibration}).
\item \textbf{A physics-informed symbolic aging equation.} We design step-invariant cumulative stress states that separate elapsed time, SOC residence and current stress, train PySR with physics penalties on 16 decorrelating SPMe conditions, and accept only equations that pass four physics gates (Section~\ref{sec:piml}). The frozen four-parameter SOH equation is benchmarked against traditional SR---the same PySR search driven by data fit and expression complexity alone, without physics penalties or feature priors---and its partially constrained ablations, LSTM and Transformer models, semi-empirical, rainflow and throughput models, and a two-RC equivalent circuit (Section~\ref{sec:res-surrogate}).
\item \textbf{Year-long closed-loop validation.} We embed the equation in both layers of a building EMS with 15-min aging-history synchronization and weekly PyBaMM-based battery-management-system (BMS) feedback, and evaluate a 30-day Pareto sweep, bill-matched throughput baselines, 365 days of operation under a dynamic wholesale-indexed tariff and PV-forecast and pack-size sensitivities (Sections~\ref{sec:ems}--\ref{sec:design} and~\ref{sec:res-pareto}--\ref{sec:res-sensitivity}).
\end{enumerate}
Relative to the conference paper, the calibrated electrochemical reference, the cumulative-state PIML-SR formulation and its gates, the three-tier benchmark, the weekly feedback architecture, the full-year multi-season study and the sensitivity analyses are new.

\begin{figure*}[tbp]
    \centering\includegraphics[width=0.85\textwidth]{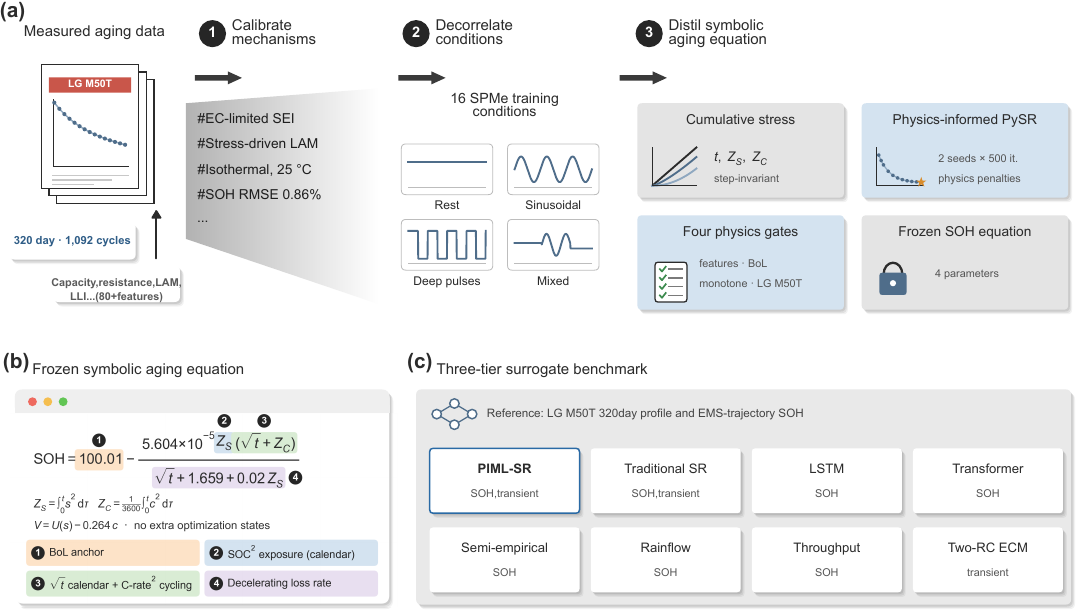}
    \caption{Overview of the physics-informed symbolic regression surrogate. (a) Three steps: calibrate a physics-based battery model (SPMe) on LG M50T aging data; generate 16 training cases designed to decorrelate time, SOC residence and current; and use physics-informed PySR to find a four-parameter SOH equation that passes four physics checks. (b) The final SOH equation and what each term means physically. (c) The surrogate models it is compared with black-box, classical aging and gray-box models.}
    \label{fig:workflow}
\end{figure*}

The remainder of the paper is organized as follows. Section~\ref{sec:piml} develops the PIML-SR surrogate, from the calibrated electrochemical reference to the frozen equations (Fig.~\ref{fig:workflow}). Section~\ref{sec:res-surrogate} validates it through an ablation and comparisons with black-box, classical aging and gray-box models. Section~\ref{sec:ems} formulates the degradation-aware multi-timescale EMS in which the equation is deployed (Fig.~\ref{fig:architecture}), and Section~\ref{sec:design} describes the case-study design. Section~\ref{sec:results} reports the case-study results, Section~\ref{sec:discussion} discusses their implications and limitations, and Section~\ref{sec:conclusions} concludes.

\section{Physics-informed symbolic regression surrogate}
\label{sec:piml}
\subsection{Overview}
\label{sec:overview}

Figure~\ref{fig:workflow} outlines how the surrogate is built. An electrochemical reference model, the single-particle model with electrolyte (SPMe) with coupled SEI and LAM degradation, is first calibrated against measured LG M50T battery aging (Section~\ref{sec:calibration}). The calibrated model is then sampled on 16 operating conditions designed to decorrelate time, SOC residence and current, and physical knowledge enters through the input representation and the admissibility constraints (Section~\ref{sec:piml-method}). Physics-informed PySR distils the samples into closed-form equations, which are accepted only if they pass four physics gates (Section~\ref{sec:training}). The surrogate has three outputs: the state of health (SOH), driven by elapsed time and two cumulative stress states; the open-circuit voltage (OCV), driven by SOC; and the closed-circuit voltage (CCV), driven by OCV and C-rate. The selected equations are frozen and used unchanged in both scheduling layers of the EMS (Section~\ref{sec:ems}) and in every case study.

\subsection{Pre-calibration of the electrochemical reference}
\label{sec:calibration}
The electrochemical reference is the SPMe in PyBaMM~\cite{Sulzer2021}, with the published LG M50T degradation parameter set~\cite{OKane2022}. We combine EC-reaction-limited SEI growth
with stress-driven LAM
under isothermal operation. The parameters were calibrated on LG M50T~\cite{Kirkaldy2024,KirkaldyData2024}, whose record spans 320~days, 1,092 aging cycles and 15 reference performance tests (RPTs).

\begin{figure}[tbp]
\centering\includegraphics[width=0.9\linewidth]{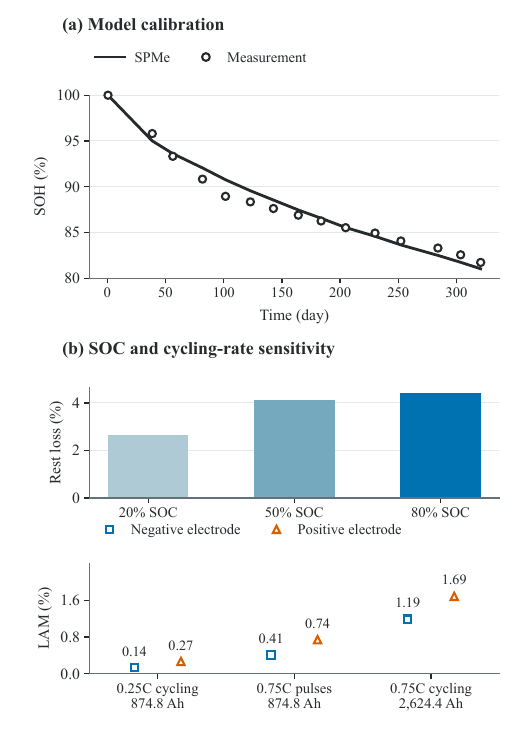}
\vspace{-0.5cm}
\caption{Calibrating the battery model on LG M50T measurement data.
(a) Measured SOH at each reference performance test and the calibrated model. (b) Top: SOH lost in 30 days of rest at 20\%, 50\% and 80\% SOC; Bottom: negative- and positive-electrode LAM after 0.25C cycling and 0.75C pulses at equal charge throughput (874.8~Ah), and after 0.75C cycling at 2,624.4~Ah; at equal throughput, the higher rate gives larger LAM.}
\label{fig:calibration}
\end{figure}

Fig.~\ref{fig:calibration}(a) show that the calibrated model follows the measured SOH over the full record. The SOH RMSE after the initial RPT is 0.86\%, and the held-out RMSE on RPT4--14 is also 0.86\%, indicating that accuracy does not deteriorate beyond the early RPTs. At RPT14 the model predicts 81.04\% SOH against a measured 81.73\% (capacity 3.94 vs 3.97~Ah).
The fit reproduces the shape of the measured results, a rapid early decline followed by deceleration, which is the signature of diffusion- or reaction-limited SEI growth.

The selected mechanism produces the two stress sensitivities that a scheduler can exploit, as shown in Fig.~\ref{fig:calibration}(b). First, calendar loss depends on rest SOC: 30 days of rest cost 2.63, 4.15 and 4.41\% at 20\%, 50\% and 80\% SOC, respectively, with LAM essentially zero, so the rest-SOC dependence is carried by SEI-driven LLI. Second, cycling loss depends on current at equal charge throughput: 874.8~Ah delivered as 0.25C cycling costs 4.30\%, whereas the same throughput delivered as 0.75C pulses costs 4.60\%, and 2,624.4~Ah at 0.75C costs 5.32\%. The extra loss at higher rate is accompanied by larger negative and positive LAM (0.41\% and 0.74\% for the pulse case against 0.14\% and 0.27\% for 0.25C). The traditional throughput counter cannot represent either effect: it assigns zero cost to rest and identical cost to the two equal-throughput protocols.

\subsection{Physics-informed methodology}
\label{sec:piml-method}
Physical knowledge enters the surrogate in three places: the design of the training conditions, the representation of the inputs and the constraints on admissible equations.

\paragraph{\textbf{Decorrelating training conditions}}
A surrogate fitted to EMS-like trajectories alone cannot separate the effects of time, SOC residence and current, because in such trajectories these quantities grow together. We therefore sample 16 parallel SPMe conditions spanning constant-SOC rest, sinusoidal cycling, deep charge--discharge pulses and mixed rest--cycling protocols.
A separate held-out
four further conditions, 30-day rest at SOC 0.4 and 0.7, 15-day sinusoidal cycling at 0.4C from SOC 0.55, and a 15-day mixed EMS-like protocol from SOC 0.32 is excluded from all model selection, but only for validation.

\paragraph{\textbf{Cumulative stress states}}
The surrogate inputs are elapsed time $t$ (s) and two cumulative stress states,
\begin{align}
Z_{S}(t) &= \int_0^t s(\tau)^2\,\mathrm{d}\tau \quad [\mathrm{s}], \label{eq:zsoc}\\
Z_{C}(t) &= \frac{1}{3600}\int_0^t c(\tau)^2\,\mathrm{d}\tau \quad [\mathrm{h}], \label{eq:zcrate}
\end{align}
where $s$ is SOC and $c$ is the single-cell C-rate. These states have three properties that matter for embedding in a controller. They are integrals, so their values do not depend on the integration step; a 1-s lower-layer trajectory and a 15-min upper-layer trajectory accumulate the same aging for the same operation. $Z_C$ does not accumulate at rest, so idle periods cannot be mistaken for cycling, whereas $Z_S$ continues to accumulate at rest and carries SOC-dependent calendar aging. And the quadratic weighting penalizes high SOC and high current more than proportionally, matching the rest-SOC and rate sensitivities of Section~\ref{sec:calibration}.

\paragraph{\textbf{Physical constraints}}
The SOH equation is further required to respect five properties of the calibrated electrochemistry. It must depend on the causal stress variables above rather than on spurious inputs; return its BoL value when no time has elapsed and no aging has accumulated; be irreversible, that is, nonincreasing in each cumulative input; decelerate convexly as aging accumulates, the signature of reaction- or diffusion-limited SEI growth (Section~\ref{sec:calibration}); and follow a power-law time dependence, encoded as an aging prior. Section~\ref{sec:training} implements these properties as loss penalties and acceptance gates.

\subsection{Training}
\label{sec:training}

\paragraph{\textbf{Feature selection}}
Each output is assigned a fixed set of required input features in advance: elapsed time $t$, $Z_S$ and $Z_C$ for SOH; SOC for OCV; and OCV and C-rate for CCV. The causal-structure penalty encodes these assignments, and gate~(i) below rejects any equation that omits a required feature. Because the SOH equation sees only the cumulative states and elapsed time, it inherits their step invariance, and the controller can evaluate it directly from the synchronized aging history (Section~\ref{sec:overview-ems}).

\paragraph{\textbf{Physics-informed loss and acceptance gates}}
The PySR search~\cite{Cranmer2023} minimizes training error together with physics penalties for the constraints of Section~\ref{sec:piml-method}: the causal feature structure, the BoL anchor, irreversibility, convex deceleration of loss and the power-law exponent prior. Candidates on the resulting Pareto fronts are then screened by four gates in order: (i) all required features are present; (ii) predictions are finite and anchored at BoL; (iii) monotonicity probes in time, SOC$^2$ and C-rate$^2$ are not violated; and (iv) the LG M50T trajectory and the spread across 24-h cases are acceptable. Gate~(iv) uses the LG M50T reference, so the LG M50T errors reported in Section~\ref{sec:res-surrogate} measure extrapolation against a published reference rather than a blinded cross-cell test.

\begin{figure}[tbp]
\centering\includegraphics[width=0.9\linewidth]{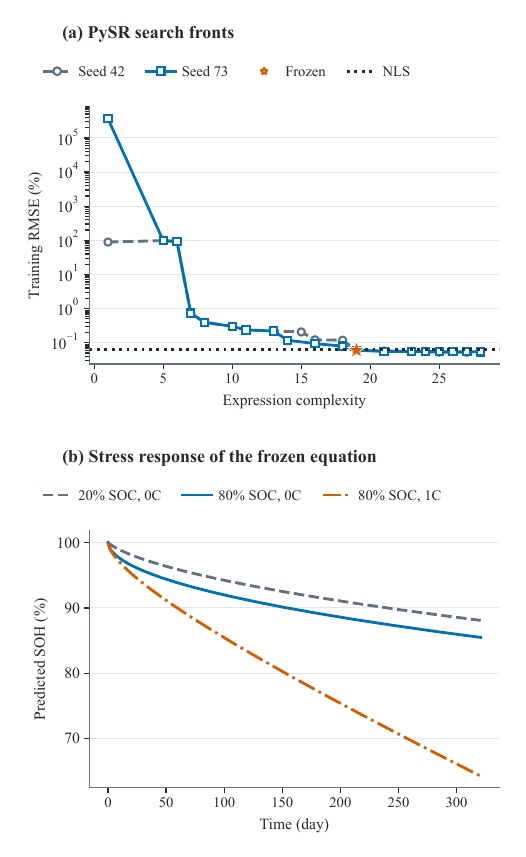}
\vspace{-0.8cm}
\caption{SOH equation selection and validation.
    (a) Each point is one candidate equation found by PySR (seeds 42 and 73)
    Star: the chosen (frozen) equation. Dotted line: a hand-written nonlinear least-squares (NLS) reference. (b) SOH predicted by the chosen equation for three idealized constant conditions: rest at 20\% SOC, rest at 80\% SOC, and a 1C current at 80\% SOC.}
\label{fig:pareto}
\end{figure}

\paragraph{\textbf{Equation selection}}
Two searches (seeds 42 and 73, 500 iterations, 70 populations) produced fronts of 16 and 19 equations, of which 3 and 5 passed all gates (Fig.~\ref{fig:pareto}a). The deployed equation comes directly from the seed-73 PySR front: complexity 19, training RMSE 0.060\%, and all four physics penalties equal to zero. A nonlinear least-squares (NLS) mixed SEI--LAM template, retained only as a reference, reaches 0.062\%; the PySR equation therefore does not depend on a hand-written template. Among gate-passing candidates, selection weighs accuracy across protocols rather than a single extrapolation score; Section~\ref{sec:res-ablation} shows why LG M50T accuracy alone is not a sufficient criterion.

\paragraph{\textbf{Frozen equations}}
The frozen SOH equation (in \%) is
\begin{equation}
\mathrm{SOH} = 100.013725 - \frac{5.603739\times10^{-5}\, Z_S\left(\sqrt{t} + Z_C\right)}{\sqrt{t} + 1.6591051 + 0.02\,Z_S},
\label{eq:soh}
\end{equation}
with $t$ and $Z_S$ in seconds and $Z_C$ in hours. SOH is expressed in percent of BoL capacity and is never divided by 100 in this work. Throughout the paper, SOH values, SOH losses and SOH errors are therefore given in \%, differences between two such quantities in percentage points (pp), and relative changes in \%. Its structure has a direct physical reading (Fig.~\ref{fig:pareto}b). Loss is proportional to SOC$^2$ , so time spent at low SOC is cheap and time at high SOC is expensive---the calendar behaviour of EC-reaction-limited SEI. The factor $\sqrt{t}+Z_C$ adds a square-root-of-time calendar contribution to a C-rate$^2$ cycling contribution, the latter standing in for stress-driven LAM. The denominator grows with both $\sqrt{t}$ and $Z_S$, so the loss rate decelerates as aging accumulates. At $t=Z_S=Z_C=0$ the equation returns 100.013725\%, i.e.\ it meets the BoL anchor to within 0.014~pp, well inside the 0.86\% calibration RMSE of the reference model; because the controller uses only SOH differences [Eq.~\eqref{eq:jdeg}], this constant offset cancels in the dispatch objective. The equation is nonincreasing in each cumulative input on the operating domain, as verified by gate~(iii). The equation has four fitted parameters and an analytic gradient.

The electrical model uses the frozen open-circuit voltage (OCV, in V)
\begin{equation}
\begin{aligned}
U(s) ={}& 4.1976953 + 0.8952628\ln s \\
&+ \bigl[0.4233747 + 0.08699696\ln s \\
&\qquad + (s+0.0068569337)^8\bigr](\ln s)^2,
\end{aligned}
\label{eq:ocv}
\end{equation}
and the closed-circuit voltage (CCV, in V)
\begin{equation}
V = U(s) - 0.26371485\,c,
\label{eq:ccv}
\end{equation}
with $c$ positive during discharge.
To simplify the optimization problem, the electrical model adds no internal states to avoid solving for them in the lower layer.
\section{Surrogate model validation}
\label{sec:res-surrogate}
This section tests the frozen surrogate before it is placed in the controller, using four data sets with distinct roles. (i) The 16 training conditions are the common fitting set: every comparator, the neural sequence models and the classical aging models are fitted to them, so differences between models are not due to training data
(ii) The four held-out conditions, excluded from all fitting and selection, test in-distribution generalization to unseen protocols and are used in the comparison with the neural models. (iii) A 14-day open-loop replay of a common second-level EMS current history, with PyBaMM as reference, tests transfer to the rest-dominated, low-rate operation that the controller will impose. (iv) The 320.7-day LG M50T trajectory (RPT0--14) tests long-horizon SOH extrapolation against measured aging;
all LG M50T SOH errors refer to this full record. The electrical comparison uses different data: cell-level voltage and power errors are computed only over the 1C constant-current discharge and 0.3C constant-current charge segments of the first ten cycles, and pack-level errors over the 14-day EMS replay against PyBaMM. Section~\ref{sec:res-ablation} isolates what the physics terms contribute, Section~\ref{sec:res-blackbox} compares the frozen SOH equation with black-box sequence models and classical aging models, and Section~\ref{sec:res-graybox} compares its electrical response with a two-RC gray-box model.

\subsection{Ablation}
\label{sec:res-ablation}
\begin{figure}[!tbp]
    \centering\includegraphics[width=0.9\linewidth]{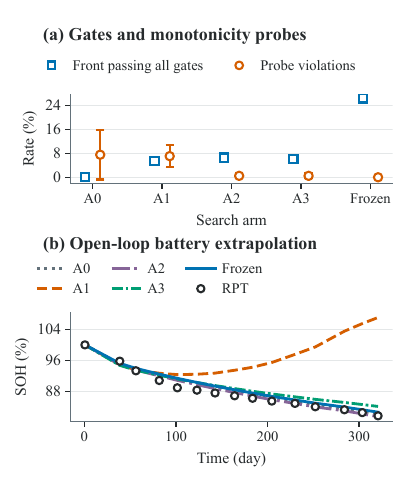}
    \vspace{-0.8cm}
    \caption{Ablation experiment results. (a) Share of equations passing all physics checks (squares, higher is better) and share of failed monotonicity checks (circles, lower is better); error bars summarize the three seeds. (b) SOH over the LG M50T test predicted by the lowest-training-error equation of each arm, compared with the measurements.}
    \label{fig:ablation}
\end{figure}

To see what each physics term contributes, we repeat the PySR search with the same data and budget, adding one group of terms at a time (Table~\ref{tab:ablation}, Fig.~\ref{fig:ablation}). A0 is traditional SR with no physics terms; A1 adds the causal prior; A2 adds BoL anchoring and monotonicity; and A3 adds the remaining convexity and power-law priors. Each arm is run with three seeds. For each arm we report the share of candidate equations that pass all physics checks, and the equation that best fits the training data, chosen without looking at any test data.

Without physics terms, no equation passes the checks, and A0 equations fail 7.5\% of the monotonicity checks. The causal prior alone (A1) does not fix this (7.0\%), and its equations can be absurd: one predicts SOH rising above 100\% (Fig.~\ref{fig:ablation}b). Adding BoL anchoring and monotonicity (A2) cuts the failures to 0.47\%. A3 adds little beyond A2, so these two terms do most of the work.

The constraints cost some accuracy in the ablation runs: averaged over the three seeds of each arm, training RMSE rises from 0.071\% (A0) to 0.18\% (A2 and A3), and EMS RMSE from 0.090\% to 0.20--0.24\%. The separate frozen search shows that this cost can be recovered: its equation reaches 0.060\% on the training data and 0.030\% on EMS operation, with no failed checks.
\begin{table}[tbp]
    \caption{Ablation experiment results: A0--A3 are the ablation arms.}
    \label{tab:ablation}
    \centering
    \adjustbox{max width=\columnwidth}{\begingroup
\small
\setlength{\tabcolsep}{3pt}
\begin{tabular}{@{}lrrrrrr@{}}
\toprule
Equation & Seed & Seeds & Pass (\%) & Probe (\%) & RPT RMSE (\%) & Final (\%) \\
\midrule
A0\_traditional\_sr & 101 & 3 & 0 & 7.51 & 1.02 & +0.52 \\
A1\_causal\_only & 42 & 3 & 5.37 & 7.04 & 12.21 & +25.32 \\
A2\_causal\_bol\_mono & 42 & 3 & 6.53 & 0.47 & 0.84 & -0.22 \\
A3\_full\_piml\_sr & 73 & 3 & 6.14 & 0.47 & 1.75 & +2.42 \\
Frozen\_piml\_sr & 73 & 1 & 26.32 & 0 & 1.30 & +0.94 \\
\bottomrule
\end{tabular}
\endgroup
}
\end{table}

A good fit to the LG M50T record alone is not enough. The reported (lowest-training-error) A0 and A2 equations are slightly closer to the LG M50T measurements than the frozen equation (1.02 and 0.84\% against 1.30\%), but A0 fails the physics checks, and both are five to eight times worse on EMS operation (0.15 and 0.24\% against 0.030\%). These single-equation values differ from the seed means above; the A0 EMS RMSE, for example, is 0.15\% for the reported equation and $0.090\pm0.051$\% across its three seeds. A2 also varies strongly between seeds on LG M50T ($1.92\pm0.94$\%). We therefore choose an equation that passes the checks and is accurate on all tests, rather than the best fit to a single data set.

\subsection{Black-box and classical aging model comparison}
\label{sec:res-blackbox}
\begin{figure}[tbp]
    \vspace{-1cm}
    \centering\includegraphics[width=\linewidth]{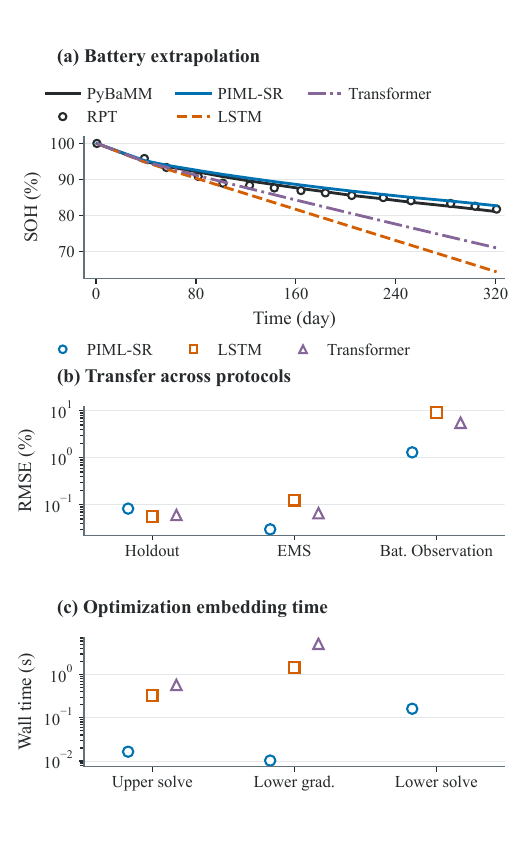}
    \vspace{-1cm}
    \caption{PIML-SR against two black-box models (LSTM and Transformer). (a) SOH over the LG M50T test, (b) SOH error on three tests: Four holdout unseen conditions; 14-day EMS replay; and the LG battery measurements (Bat.\ Observation), (c) Computing time inside the optimizer.}
    \label{fig:ml}
\end{figure}
\paragraph{\textbf{Black-box models}}
We train an LSTM and a Transformer on the same 16 conditions (Table~\ref{tab:ml}, Fig.~\ref{fig:ml}). On four unseen conditions similar to the training data, the black-box models are slightly more accurate than PIML-SR (0.056 and 0.061\% against 0.083\%). However, on the 14-day EMS profile their SOH error is 0.12 and 0.066\% against 0.030\%, and on year-long LG M50T real operation profile it is 9.15 and 5.55\% against 1.30\%. Figure~\ref{fig:ml}a shows why: real aging slows down over time, but the black-box models keep the early aging rate and predict far too much aging by the end, whereas PIML-SR follows the measurements.

\begin{table}[tbp]
\caption{PIML-SR against two black-box models: accuracy and computing time. }
\label{tab:ml}
\centering
\adjustbox{max width=\columnwidth}{\begingroup
\small
\setlength{\tabcolsep}{3pt}
\begin{tabular}{@{}llrrr@{}}
\toprule
Quantity & Unit & PIML-SR & LSTM & Transformer \\
\midrule
Holdout RMSE & \% & 0.083 & 0.056 & 0.061 \\
EMS RMSE & \% & 0.030 & 0.12 & 0.066 \\
RPT RMSE & \% & 1.30 & 9.15 & 5.55 \\
RPT final error & \% & +0.94 & -17.44 & -10.77 \\
Model parameters & count & 4 & 8593 & 28481 \\
Single forward pass & ms & 0.033 & 0.24 & 0.41 \\
Upper solve (selected warm run) & s & 0.016 & 0.33 & 0.58 \\
Lower gradient (900 steps) & s & 0.010 & 1.46 & 5.17 \\
Lower solve (900 steps) & s & 0.16 & Unmeasured & Unmeasured \\
\bottomrule
\end{tabular}
\endgroup
}
\end{table}

PIML-SR is also far cheaper inside the optimizer (Fig.~\ref{fig:ml}c). It has 4 parameters, against 8,593 and 28,481 for the black-box models. An upper-layer solve takes 0.016~s against 0.33 and 0.58~s. One gradient of the 900-step lower layer takes 0.010~s against 1.46 and 5.17~s; the full lower-layer solve takes 0.16~s with PIML-SR and was not run with the black-box models because they failed to converge within a reasonable time.

\begin{figure}[!tbp]
\centering\includegraphics[width=0.9\linewidth]{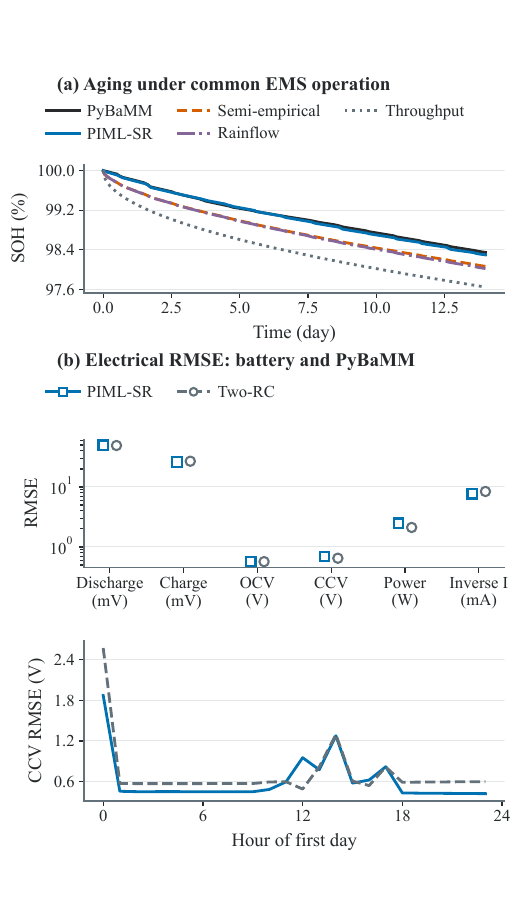}
\vspace{-1cm}
\caption{PIML-SR against classical aging models and a two-RC circuit model. (a) SOH over the same 14-day building-operation profile from PyBaMM (reference), PIML-SR and the semi-empirical, rainflow and throughput models, shown hourly. (b) Voltage and power errors of PIML-SR and the two-RC model against LG M50T measurements and building-operation profile from PyBaMM.}
\label{fig:classical}
\end{figure}

\paragraph{\textbf{Classical aging models}}
We also fit three classical models to the same cases: a throughput model~\cite{schmalstieg2014holistic}, a semi-empirical power law~\cite{wang2011cycle} and a rainflow-counting model~\cite{xu2016modeling} (Table~\ref{tab:classical}, Fig.~\ref{fig:classical}a). On the 14-day EMS profile, PIML-SR is 9 to 22 times more accurate (0.030\% against 0.27, 0.29 and 0.65\%), and all three classical models predict too much aging when the battery mostly rests. On the heavily cycled battery cell, the semi-empirical and rainflow models do better (0.84 and 0.98\% against 1.30\%). Classical models thus suit heavy cycling, not the light, rest-dominated use of a building-integrated battery. The fitted rainflow model also predicts less damage at higher current, the opposite of the physics, and is not smooth, so it is poorly suited to gradient-based 1-s dispatch.

\subsection{Gray-box model comparison}
\label{sec:res-graybox}
The two-RC equivalent circuit is a gray-box model whose resistor--capacitor branches represent transient polarization~\cite{Kim2019a,zhao2022transient}. It therefore tests whether the static PIML-SR voltage model [Eqs.~\eqref{eq:ocv} and~\eqref{eq:ccv}] loses accuracy in the transient electrical quantities, voltage, current and power, that the dispatch acts on.
Electrically, the static PIML-SR voltage model is comparable to the two-RC model (Table~\ref{tab:classical}, Fig.~\ref{fig:classical}b).
Over the first ten LG M50T cycles, the cell CCV RMSE is 49.73 against 49.13~mV in discharge and 26.10 against 26.88~mV in charge. At pack level against PyBaMM, the OCV RMSEs are nearly identical (0.57~V for both), the two-RC model is more accurate in CCV (0.65 against 0.69~V) and power (2.11 against 2.49~W), and PIML-SR is more accurate in inverse current (7.69 against 8.41~mA), the quantity that the dispatch actually commands. The two-RC model would, however, add 1,800 dynamic states to each 900-step lower-layer NLP, whereas PIML-SR adds none. For dispatch purposes the small CCV accuracy loss buys a substantially smaller optimization problem.

\begin{table}[tbp]
    \caption{PIML-SR against classical aging models and a two-RC circuit model in terms of (a) SOH and (b) transient electrical quantities.}
    \label{tab:classical}
    \centering
    \adjustbox{max width=\columnwidth}{\begingroup
\small
\setlength{\tabcolsep}{5pt}
\begin{tabular}{@{}lcrr@{}}
\toprule
\multicolumn{4}{@{}l@{}}{\textbf{(a) 14-day EMS SOH for PIML-SR and classical aging models}} \\
Aging model & Final SOH (\%) & SOH RMSE & SOH MAE \\
\cmidrule{1-4}
PIML-SR & \textbf{98.295} & \textbf{0.030} & \textbf{0.025} \\
Semi-empirical & 98.064 & 0.268 & 0.264 \\
Rainflow & 98.019 & 0.288 & 0.282 \\
Throughput & 97.644 & 0.648 & 0.638 \\
\addlinespace[2pt]
\midrule
\multicolumn{4}{@{}l@{}}{\textbf{(b) Electrical RMSE for PIML-SR and the 2RC model}} \\
Electrical quantity & Unit & PIML-SR & 2RC \\
\cmidrule{1-4}
\multicolumn{4}{@{}l@{}}{\emph{14-day EMS RMSE against PyBaMM reference}} \\
\midrule
OCV & V & \textbf{0.5669} & 0.5679 \\
CCV & V & 0.6896 & \textbf{0.6479} \\
Power & W & 2.489 & \textbf{2.112} \\
Current from power (inverse current) & mA & \textbf{7.690} & 8.407 \\
\addlinespace[2pt]
\midrule
\multicolumn{4}{@{}l@{}}{\emph{Cell RMSE against LG M50T measurements, first ten cycles}} \\
\midrule
CCV (1C discharge) & mV & 49.73 & \textbf{49.13} \\
Power (1C discharge) & W & 0.2486 & \textbf{0.2456} \\
\addlinespace[2pt]
CCV (0.3C charge) & mV & \textbf{26.10} & 26.88 \\
Power (0.3C charge) & W & \textbf{0.03916} & 0.04030 \\
\addlinespace[2pt]
\bottomrule
\end{tabular}
\endgroup
}
\end{table}
\section{Degradation-aware multi-timescale EMS}
\label{sec:ems}

\subsection{Overview}
\label{sec:overview-ems}
\label{sec:microgrid}

\begin{figure*}[tbp]
\centering\includegraphics[width=\textwidth]{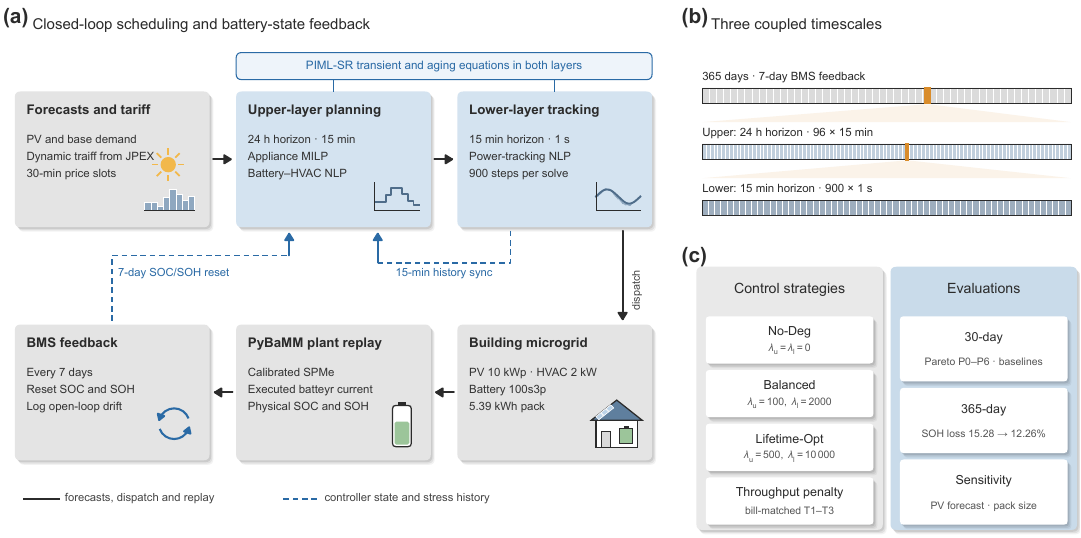}
\caption{The degradation-aware energy management system (EMS). (a) Operation flow. The upper layer plans the day (24~h ahead, 15-min steps) from forecasts and the dynamic tariff,
the lower layer follows this plan second by second (15~min ahead, 1-s steps),
(b) The three time scales of the one-year scheduling, (c) The control strategies and how they are evaluated.}
\label{fig:architecture}
\end{figure*}

Figure~\ref{fig:architecture} summarizes the studied building microgrid and the closed-loop EMS that schedules it. A 10~kWp PV array, base demand, shiftable appliances and an HVAC unit share a grid connection billed under a dynamic tariff.
The battery is a 100-series, 3-parallel (100s3p) pack of LG M50T cells with a pack energy of 5.39~kWh and a measured BoL C/10 cell capacity of 4.86~Ah. The HVAC unit is rated at 2.0~kW for both cooling and heating, with coefficients of performance of 2.5 and 3.0, respectively.

Two feedback loops stop the surrogate from drifting. Every 15~min, the upper layer starts from the battery's actual stress history (throughput, SOC$^2$, C-rate$^2$ and elapsed time), not from its own earlier prediction. Every 7 days, the executed battery operation current profile is rerun through the PyBaMM model and the controller's SOC and SOH are reset to the true values. This design mirrors periodic BMS recalibration in practice, and it also quantifies how far the surrogate wanders when left uncorrected for a week (Section~\ref{sec:res-year}).

\subsection{Hierarchical scheduling and degradation objective}
\label{sec:hier}
The upper layer plans over 24~h at 15-min resolution (Fig.~\ref{fig:architecture}a,b). A mixed-integer linear program (MILP), solved with Gurobi~\cite{gurobi2026}, schedules shiftable appliances, and a nonlinear program (NLP) co-optimizes battery and HVAC dispatch against the forecast PV, base demand, tariff and comfort reference. The lower layer re-optimizes battery power every 15~min over a 900-step, 1-s horizon to track the upper-layer setpoint while absorbing PV fluctuations. Both NLPs are solved with MadNLP~\cite{pacaud2026condensed}, and the frozen PIML-SR equations [Eqs.~\eqref{eq:soh}--\eqref{eq:ccv}] propagate SOC and the cumulative states within each horizon, providing exact first- and second-order derivatives. The grid bill is the slot-wise product of the quarter-hour tariff $p_k$ and purchased energy $E_k^{\mathrm{buy}}$,
\begin{equation}
B = \sum_k p_k\,E_k^{\mathrm{buy}},
\label{eq:bill}
\end{equation}
and exported surplus earns no revenue. The degradation term in both layers is
\begin{equation}
J_{\mathrm{deg}} = \lambda\,\bigl(\mathrm{SOH}[0]-\mathrm{SOH}[T]\bigr),
\label{eq:jdeg}
\end{equation}
where $T$ is the horizon end, SOH is the percentage value of Eq.~\eqref{eq:soh}, so that $\mathrm{SOH}[0]-\mathrm{SOH}[T]$ is in pp, and $\lambda$ takes separate values $\lambda_{\mathrm{u}}$ and $\lambda_{\mathrm{l}}$ in the upper and lower layers. The throughput baseline replaces Eq.~\eqref{eq:jdeg} with $\lambda\,(Q[T]-Q[0])$, using the scheduler's smoothed single-cell ampere-hour counter $Q$ (Ah).

\subsection{Upper planning layer}
\label{sec:upper}
Over the 24-h upper planning horizon ($t \in \mathcal{T}_u = \{0,\dots,H_u-1\}$, $H_u = 96$, $\Delta t_u = 900$~s), the quarter-hourly electrical energy balance enforces no grid export:
\begin{equation}
\begin{aligned}
E_{\mathrm{dem},t} + E_{\mathrm{curt},t} + E_{\mathrm{hvac},t} &= E_{\mathrm{grid},t} + \hat{E}_{\mathrm{pv},t} + E_{\mathrm{battery},t}\\
E_{\mathrm{hvac},t} &= P_{\mathrm{hvac},t}^{\mathrm{rated}}\,u_{\mathrm{hvac},t}\,\frac{\Delta t_u}{3600}\\
E_{\mathrm{battery},t} &= \frac{N_s N_p}{1000}\,V_{\mathrm{cc},t}\,I_{\mathrm{cell},t}\,\frac{\Delta t_u}{3600}\\
\label{eq:upper_energy_balance}
\end{aligned}
\end{equation}
where $E_{\mathrm{dem},t} = E_{\mathrm{base},t} + E_{\mathrm{shift},t}$ (kWh) combines the non-shiftable building load and the shiftable-appliance schedule obtained from the preceding MILP stage, $\hat{E}_{\mathrm{pv},t}$ (kWh) is the forecast 10~kWp PV generation, $E_{\mathrm{grid},t} \ge 0$ and $E_{\mathrm{curt},t} \ge 0$ (kWh) are the grid purchase ($E_k^{\mathrm{buy}}$ in Eq.~\eqref{eq:bill}) and PV curtailment, $u_{\mathrm{hvac},t} \in [0,1]$ is the normalized HVAC modulation ratio, $N_s = 100$ and $N_p = 3$ are the numbers of series and parallel cells, and $I_{\mathrm{cell},t}$ (A) is the single-cell, discharge-positive current. The cell current is limited to $|I_{\mathrm{cell},t}| \le 0.8\,Q_{\mathrm{cell}}$ (0.8C, with $Q_{\mathrm{cell}}$ the cell capacity in Ah), and $\mathrm{SOC}_t \in [0.20,0.90]$ and $V_{\mathrm{cc},t} \in [3.05,3.95]$~V are enforced at both the interval-start state $\mathrm{SOC}_t$ and the interval-end state $\mathrm{SOC}_{t+1}$.

Indoor air temperature evolves according to a discrete first-order single-zone thermal equivalent circuit model~\cite{Mitsunaga2026},
\begin{multline}
T_{\mathrm{in},t+1} = \Bigl(1 - \frac{\Delta t_u}{\tau_b}\Bigr) T_{\mathrm{in},t} + \frac{\Delta t_u}{\tau_b}\Bigl[ T_{\mathrm{out},t} \\
- 1000\,R_b \bigl( Q_{\mathrm{rem},t}\,u_{\mathrm{hvac},t} - \alpha_{\mathrm{sol}}\,G_t \bigr) \Bigr],
\label{eq:rc_thermal}
\end{multline}
with thermal resistance $R_b$(K\,W$^{-1}$), thermal capacitance $C_b$ (J\,K$^{-1}$), time constant $\tau_b$ (s), solar aperture gain $\alpha_{\mathrm{sol}}$, outdoor air temperature $T_{\mathrm{out},t}$ ($^\circ$C) and global horizontal irradiance $G_t$ (kW\,m$^{-2}$).
Under the Osaka seasonal HVAC calendar $m_t \in \{-1,0,+1\}$, the rated electrical input $P_{\mathrm{hvac},t}^{\mathrm{rated}}$ and the signed full-load heat-removal rate $Q_{\mathrm{rem},t}$ (kW) are
\begin{equation}
\bigl(P_{\mathrm{hvac},t}^{\mathrm{rated}},\, Q_{\mathrm{rem},t}\bigr) =
\begin{cases}
(2.0,\, +5.0), & m_t = -1 \ \text{(cooling)},\\
(0,\, 0), & m_t = 0 \ \text{(transition)},\\
(2.0,\, -6.0), & m_t = +1 \ \text{(heating)},
\end{cases}
\label{eq:seasonal_hvac_modes}
\end{equation}
with cooling ($\mathrm{COP}_c = 2.5$) from 1 June to 31 October, heating ($\mathrm{COP}_h = 3.0$) from 20 November to 31 March, and transition from 1 April to 31 May and 1 to 19 November.

Comfort is measured with the predicted mean vote (PMV) and the predicted percentage of dissatisfied (PPD)~\cite{Fanger1970,ISO7730}.
A linear $\widehat{\mathrm{PMV}}_t(T) = \theta_{0,t} + \theta_{1,t} T$ is fitted to past PMV values.
$\mathrm{PMV} = 0$ gives the ideal temperature, and $|\mathrm{PMV}| \le 0.5$ ($\mathrm{PPD} \le 10\%$) gives the comfort band:
\begin{equation}
T_{\mathrm{ref},t} = -\frac{\theta_{0,t}}{\theta_{1,t}}, \qquad
T_{\mathrm{ub/lb},t}^{\mathrm{occ}} = T_{\mathrm{ref},t} \pm \frac{0.5}{\theta_{1,t}}.
\label{eq:pmv_band}
\end{equation}
In transition mode ($m_t = 0$) the HVAC is off ($u_{\mathrm{hvac},t} = 0$, $s_t = 0$). Otherwise, for $t \in \mathcal{A} = \{t \in \mathcal{T}_u : m_t \neq 0\}$, soft bounds apply:
\begin{equation}
T_{\mathrm{lb},t} - s_t \le T_{\mathrm{in},t} \le T_{\mathrm{ub},t} + s_t, \qquad 0 \le s_t \le \bar{s}_t,
\label{eq:temp_soft_bounds}
\end{equation}
where the bounds are the comfort band when occupied ($o_t = 1$) and 20--30~$^\circ$C when empty. The slack is capped at $\bar{s}_t = 5$~$^\circ$C unless the HVAC physically cannot do better.

The upper-layer optimizer minimizes a dimensionless weighted sum of electricity bill, thermal-comfort deviation, comfort-slack penalty and horizon battery degradation:
\begin{equation}
\begin{aligned}
    \min\; J_u = & \omega J_{\mathrm{bill}} + (1 - \omega) J_{\mathrm{comf}} + \lambda_{\mathrm{slack}} \sum_{t \in \mathcal{A}} s_t + \lambda_{\mathrm{u}}\, \Delta D_u,\\
    J_{\mathrm{bill}} = & \frac{\sum_{t \in \mathcal{T}_u} c_t E_{\mathrm{grid},t} - J_{\mathrm{utopia}}}{S_{\mathrm{bill}}},\\
    J_{\mathrm{comf}} = & \frac{\sum_{t \in \mathcal{T}_u} \tilde{o}_t \left(T_{\mathrm{in},t} - T_{\mathrm{ref},t}\right)^2}{S_{\mathrm{comf}}},
\end{aligned}
\label{eq:upper_objective}
\end{equation}
where $c_t$ (JPY/kWh) is the dynamic tariff ($p_k$ in Eq.~\eqref{eq:bill}), $\omega = 0.5$ assigns equal dimensionless weight to electricity cost and comfort, $\tilde{o}_t = o_t\,\mathbb{I}(m_t \neq 0)$ activates the comfort term only during occupied active-HVAC slots (the term is omitted if $\sum_t \tilde{o}_t = 0$), and $\lambda_{\mathrm{slack}} = 100$.
The normalization scales are computed directly from the inputs without auxiliary NLP solves. $J_{\mathrm{utopia}} = \sum_t c_t E_{\mathrm{grid},t}^{\mathrm{app}}$ is the bill of the MILP appliance stage, $J_{\mathrm{base}} = \sum_t c_t E_{\mathrm{dem},t}$, and, with $M = \max(|J_{\mathrm{base}}|, |J_{\mathrm{utopia}}|, 1)$,
\begin{equation}
S_{\mathrm{bill}} =
\begin{cases}
|J_{\mathrm{base}} - J_{\mathrm{utopia}}|, & |J_{\mathrm{base}} - J_{\mathrm{utopia}}| > 10^{-8} M,\\
M, & \text{otherwise},
\end{cases}
\label{eq:sbill}
\end{equation}
while $S_{\mathrm{comf}} = \sum_t \tilde{o}_t (T_{\mathrm{ub},t}^{\mathrm{occ}} - T_{\mathrm{ref},t})^2$ when this sum exceeds $10^{-8}$ and $S_{\mathrm{comf}} = 1$ otherwise. The degradation term is $\Delta D_u = \mathrm{SOH}[0] - \mathrm{SOH}[H_u]$, the SOH loss over the horizon in pp [Eq.~\eqref{eq:jdeg}], or the single-cell ampere-hour throughput $Q[H_u] - Q[0]$ (Ah) in the throughput baseline. Because the other terms of $J_u$ are dimensionless, $\lambda_{\mathrm{u}}$ has units of pp$^{-1}$ (Ah$^{-1}$ in the throughput baseline); it takes the values $\{0, 100, 500\}$ for \NoDeg, \Bal\ and \LifeOpt.

\subsection{Lower tracking layer}
\label{sec:lower}
Over each 15-min lower horizon ($\tau \in \mathcal{T}_l = \{0,\dots,H_l-1\}$, $H_l = 900$, $\Delta t_l = 1$~s), the lower-layer optimizer enforces the second-by-second energy balance and a $\pm 30\%$ tracking band around the upper-layer battery power reference $P_{\mathrm{ref},\tau}$ (kW):

\begin{equation}
\begin{aligned}
 E_{\mathrm{dem},\tau}^{(l)} + E_{\mathrm{curt},\tau}^{(l)} &= E_{\mathrm{grid},\tau}^{(l)} + \hat{E}_{\mathrm{pv},\tau}^{(l)}+E_{\mathrm{batt},\tau}^{(l)},\\
 E_{\mathrm{batt},\tau}^{(l)} &= P_{\mathrm{batt},\tau}\, \frac{\Delta t_l}{3600},\\
 P_{\mathrm{batt},\tau} &= \frac{N_s N_p}{1000}\, V_{\mathrm{cc},\tau}\, I_{\mathrm{cell},\tau} \\
 &= P_{\mathrm{ref},\tau} + 0.30\,\lvert P_{\mathrm{ref},\tau}\rvert\,\xi_\tau,
\end{aligned}
\label{eq:lower_energy_balance}
\end{equation}
with $\xi_\tau \in [-1,1]$, and $\xi_\tau = 0$ fixed whenever $P_{\mathrm{ref},\tau} = 0$. The lower layer minimizes grid energy import plus horizon degradation,
\begin{equation}
\min\; J_l = \sum_{\tau \in \mathcal{T}_l} E_{\mathrm{grid},\tau}^{(l)} + \lambda_{\mathrm{l}}\, \Delta D_l,
\label{eq:lower_objective}
\end{equation}
where $\Delta D_l = \mathrm{SOH}[0] - \mathrm{SOH}[H_l]$ in pp, or the single-cell ampere-hour throughput increment in the throughput baseline. Because the first term is grid energy in kWh, $\lambda_{\mathrm{l}}$ has units of kWh\,pp$^{-1}$ (kWh\,Ah$^{-1}$ in the throughput baseline); it takes the values $\{0, 2000, 10000\}$ for \NoDeg, \Bal\ and \LifeOpt.

\section{Case-study design}
\label{sec:design}
Sections~\ref{sec:piml} and~\ref{sec:res-surrogate} showed that the frozen equation predicts aging accurately on its own. The case studies ask the question that matters in practice: once the equation is inside the controller, does the battery actually last longer, what does it cost, and is it worth it? Every result is judged on an independent PyBaMM replay of the executed current, never on the controller's own prediction, so the surrogate does not grade itself. Three studies each test one claim, and their results are reported in Section~\ref{sec:results}:
\begin{itemize}
\item The \emph{trade-off study} checks that penalizing predicted SOH loss saves more battery life per yen than the usual throughput penalty;
\item The \emph{year-long study} checks that the savings hold in every season without hurting comfort, and that the surrogate stays close to the true battery between weekly corrections;
\item The \emph{sensitivity study} checks that the savings do not rely on perfect PV forecasts or on one battery size.
\end{itemize}

\subsection{Long-term scenario and data}
\label{sec:scenario}
The year-long scenario covers fiscal year 2025, from 1 April 2025 to 31 March 2026 (365 days). The quarter-hour input set (forecast PV, base demand and tariff) contains 35,136 rows, i.e.\ 366 days: the 365 simulated days (35,040 rows) plus one look-ahead day (1 April 2026, 96 rows) that the 24-h horizon of the last simulated day requires. The look-ahead day is used only for planning and is excluded from all reported bills and aging results. A separate set of 17 history days preceding 1 April 2025 is used only to fit the comfort model (Section~\ref{sec:upper}) and is not part of the 35,136 rows. The lower layer uses 31,536,000~s (365 days) of measured 1-s PV, and the MILP schedules 2,196 appliance tasks. The tariff (JPY/kWh) has 30-min slots, each applied to both quarter-hours without interpolation; it ranges from 0.01 to 45.01~JPY/kWh. HVAC follows the Osaka seasonal calendar of Eq.~\eqref{eq:seasonal_hvac_modes}.

\subsection{Strategies}
\label{sec:strategies}
Three strategies are compared throughout, named as in the evidence package: \textbf{\NoDeg} ($\lambda_{\mathrm{u}}=\lambda_{\mathrm{l}}=0$), \textbf{\Bal} ($\lambda_{\mathrm{u}}=100$, $\lambda_{\mathrm{l}}=2000$) and \textbf{\LifeOpt} ($\lambda_{\mathrm{u}}=500$, $\lambda_{\mathrm{l}}=10000$). In the 30-day sweep these correspond to cases P0, P4 and P6. In the trade-off study, P1--P5 interpolate between these settings, and three throughput-penalty controllers (T1--T3) replace Eq.~\eqref{eq:jdeg} with the throughput term of Section~\ref{sec:hier}; their weights are listed with the results in Table~\ref{tab:pareto}.

\subsection{Evaluation metrics}
\label{sec:metrics}
\paragraph{\textbf{Battery aging}} Aging is never read from the controller's own surrogate. Instead, the current that the controller actually executed is rerun through the PyBaMM model, and the SOH loss is the SOH at the start minus the SOH at the end, in \%.

\paragraph{\textbf{Battery use}} Battery use is counted in equivalent full cycles,
\begin{equation}
\mathrm{FEC} = \frac{Q_{\mathrm{Ah}}}{2\times 4.86\,\mathrm{Ah}},
\label{eq:fec}
\end{equation}
where $Q_{\mathrm{Ah}}$ is the total charge passed through one cell, charging plus discharging, and 4.86~Ah is the capacity of a new cell. One full charge plus one full discharge counts as one cycle.

\paragraph{\textbf{Comfort}} Comfort is reported in two ways. The \emph{all-occupied} rate is the share of occupied time with the room inside the comfort band, including the spring and autumn transition periods when the HVAC is off. The \emph{controllable} rate counts discomfort only when the HVAC could have prevented it: times when the comfort band lay beyond the temperatures that the HVAC could physically reach are excluded. The gap between the two rates is discomfort that no strategy could remove.

\paragraph{\textbf{Cost}} Battery wear is turned into money by assuming that the battery is used up once it has lost 20\% SOH (end of life at 80\% SOH), so losing $L$\% of SOH uses up $L/20$ of its value:
\begin{equation}
C_{\mathrm{deg}} = c_{\mathrm{cap}}\times E_{\mathrm{pack}}\times\frac{L}{20\,\%},\qquad C_{\mathrm{tot}} = B + C_{\mathrm{deg}},
\label{eq:cost}
\end{equation}
where $c_{\mathrm{cap}}$ is the battery price (USD/kWh), $E_{\mathrm{pack}}=5.39$~kWh is the pack size and $B$ is the electricity bill. Costs are not discounted over time.

\section{Case-study results}
\label{sec:results}

\subsection{Trade-off and control baselines}
\label{sec:res-pareto}
\begin{figure}[tbp]
\centering\includegraphics[width=\linewidth]{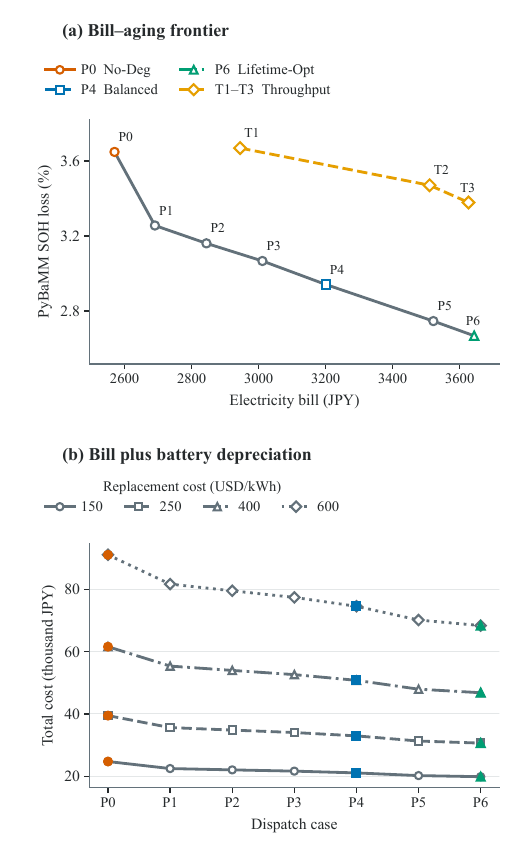}
\caption{Trade-off between battery aging and electricity cost over 30 days. (a) Electricity bill against SOH loss for the PIML-SR settings P0--P6 and the throughput settings T1--T3. (b) Bill plus battery wear cost for P0--P6 at battery prices of 150, 250, 400 and 600~USD/kWh, one line style per price. Highlighted points mark the \NoDeg, \Bal\ and \LifeOpt\ strategies.}
\label{fig:frontier}
\end{figure}

Before committing to a year of simulation, we swept the degradation weight over a representative 30-day operation in August (Fig.~\ref{fig:frontier}, Table~\ref{tab:pareto}). Seven PIML-SR cases, P0 (\NoDeg) to P6, raise $(\lambda_{\mathrm{u}},\lambda_{\mathrm{l}})$ from $(0,0)$ to $(500,10000)$. The electricity bill rises monotonically from 2,570 to 3,643~JPY while physical SOH loss falls monotonically from 3.65 to 2.67\%, and all seven cases are nondominated: no tested case is both cheaper and less aging (Fig.~\ref{fig:frontier}a). The first increment is the most efficient: P1 costs 120.5~JPY more than P0 and saves 0.39~pp of SOH, whereas each later step saves 0.08--0.20~pp for 122--321~JPY.

\begin{table}[tbp]
\caption{30-day results for each controller setting. P0--P6 penalize aging predicted by PIML-SR, from no penalty (P0) to the strongest (P6); T1--T3 penalize charge throughput instead. $\lambda_{\mathrm{u}}$, $\lambda_{\mathrm{l}}$: degradation weights of the upper and lower layers. Bill: electricity cost. Cost: bill plus battery wear cost for 250~USD/kWh.}
\label{tab:pareto}
\centering
\adjustbox{max width=\linewidth}{\begingroup
\small
\setlength{\tabcolsep}{3pt}
\begin{tabular}{@{}lrrrrrrr@{}}
\toprule
Case & $\lambda_{\mathrm{u}}$ & $\lambda_{\mathrm{l}}$ & Bill (JPY) & Loss (pp) & Cell Ah & Mean SOC & Cost (JPY)\\
\midrule
P0 & 0 & 0 & 2570 & 3.65 & 374.5 & 0.38 & 39480 \\
P1 & 10.00 & 200.0 & 2691 & 3.26 & 241.8 & 0.29 & 35630 \\
P2 & 30.00 & 600.0 & 2844 & 3.16 & 214.5 & 0.27 & 34820 \\
P3 & 60.00 & 1200 & 3011 & 3.07 & 185.6 & 0.25 & 34030 \\
P4 & 100.0 & 2000 & 3200 & 2.94 & 142.8 & 0.23 & 32950 \\
P5 & 250.0 & 5000 & 3521 & 2.75 & 79.59 & 0.21 & 31300 \\
P6 & 500.0 & 10000 & 3643 & 2.67 & 43.43 & 0.20 & 30630 \\
T1 & 0.015 & 0.30 & 2945 & 3.67 & 106.9 & 0.40 & 40060 \\
T2 & 0.020 & 0.40 & 3510 & 3.47 & 42.16 & 0.32 & 38620 \\
T3 & 0.021 & 0.42 & 3626 & 3.38 & 29.00 & 0.30 & 37800 \\
\bottomrule
\end{tabular}
\endgroup
}
\end{table}

\begin{figure*}[tbp]
\vspace{-1cm}
\centering\includegraphics[width=0.9\textwidth]{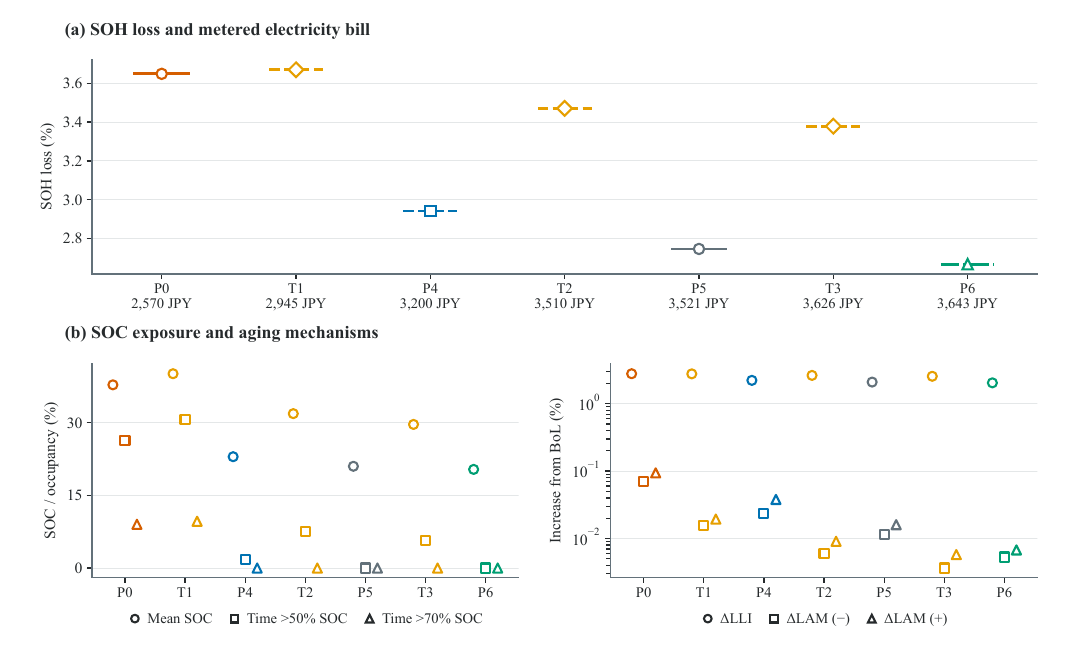}
\vspace{-0.5cm}
\caption{Matched bill comparison. (a) SOH loss and electricity bill of each case; the bills of P6 and T3 are close enough to compare directly. (b) Left: mean SOC and share of time above 50\% and 70\% SOC. Right: increases in lithium-inventory loss and negative- and positive-electrode active-material loss from the fresh cell.}
\label{fig:baselines}
\end{figure*}

The throughput baselines T1--T3 lie entirely off this frontier. Each is strictly dominated by at least one PIML-SR case: T1 by P0--P2, T2 by P1--P4 and T3 by P1--P5 (Fig.~\ref{fig:frontier}a). The cleanest comparison is at a matched bill (Fig.~\ref{fig:baselines}). The bill of P6 is 3,643~JPY, about 0.46\% (17~JPY) higher than the 3,626~JPY of T3 and inside the 2\% matching tolerance, yet P6 loses 2.67\% of SOH against 3.38\% for T3: a 21.0\% relative reduction in SOH loss. Surprisingly, P6 achieves this with 14.43~Ah \emph{more} cell throughput than T3. The difference lies in where the battery sits: P6's mean SOC is 0.093 lower and its share of time above 50\% SOC is 5.6~pp lower, and its LLI increment is 0.51~pp smaller, whereas its LAM increments are marginally larger (by 0.0017 and 0.0010~pp). The PIML-SR controller therefore saves life mainly by avoiding high-SOC residence, which drives EC-reaction-limited SEI growth, not by cycling less. T1 shows the opposite failure: it cuts throughput by 71.4\% relative to P0, but raises mean SOC to 0.40 and keeps the battery above 70\% SOC for 9.7\% of the time, so its physical loss (3.67\%) is slightly \emph{higher} than \NoDeg. A throughput penalty can make a battery idle at high charge, which is precisely what calendar aging punishes.

Once depreciation is priced [Eq.~\eqref{eq:cost}], the frontier becomes a cost curve (Fig.~\ref{fig:frontier}b, Table~\ref{tab:pareto}). For battery price of 250~USD/kWh, the bill plus depreciation falls from 39,477~JPY for P0 to 30,631~JPY for P6, a net saving of 8,846~JPY over 30 days. P6 is the least-cost PIML-SR case at all four replacement prices (150, 250, 400 and 600~USD/kWh), and it was carried to the year-long study as \LifeOpt, with P4 as the intermediate \Bal\ strategy.

\subsection{Year-long continuous operation and seasonal dynamics}
\label{sec:res-year}
\begin{figure*}[tbp]
\vspace{-1cm}
\centering\includegraphics[width=0.9\textwidth]{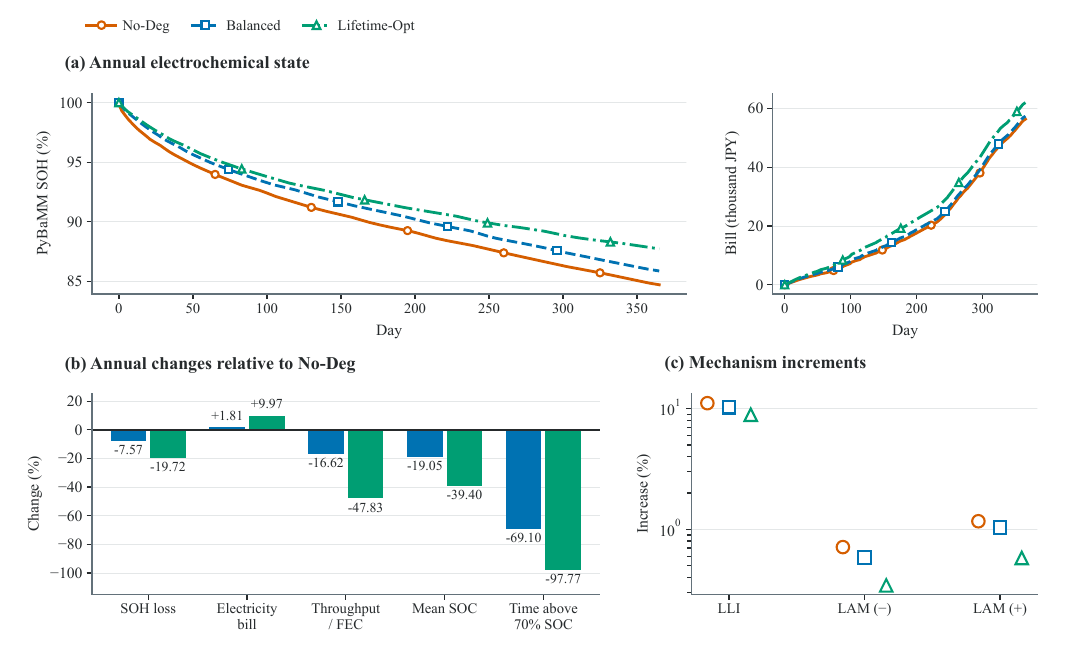}
\vspace{-0.5cm}
\caption{One year of operation. (a) Left: SOH at the end of each day (PyBaMM); right: cumulative electricity bill, for the three strategies. (b) Yearly change of \Bal\ (blue) and \LifeOpt\ (green) relative to \NoDeg in percent.
(c) Increase over the year in LLI and in negative- and positive-electrode LAM from the fresh cell.}
\label{fig:annual}
\end{figure*}

Figure~\ref{fig:annual} summarizes 365 days of closed-loop operation for the three strategies; the full annual and seasonal values are listed in Table~\ref{tab:annual} (\ref{app:annual}). Physical SOH falls to 84.72\%, 85.88\% and 87.74\%, corresponding to annual losses of 15.28, 14.12 and 12.26\%. Relative to \NoDeg, \Bal\ reduces SOH loss by 1.16~pp (7.57\% relative) for a 1.81\% higher bill (57,419 against 56,397~JPY), and \LifeOpt\ reduces it by 3.01~pp (19.72\% relative) for a 9.97\% higher bill (62,019~JPY). The extra bill of \LifeOpt\ accrues in every season and is largest in summer (Table~\ref{tab:annual}), when price spreads give stored energy its highest arbitrage value. Cell throughput falls from 4,351 to 3,628 and 2,270~Ah, or 447.67, 373.28 and 233.57~FEC per year by Eq.~\eqref{eq:fec}. The strategies differ even more in SOC exposure: mean SOC is 0.42, 0.34 and 0.25, and the share of time above 70\% SOC is 11.4\%, 3.5\% and 0.26\%.

The mechanism decomposition explains why high-SOC exposure matters (Fig.~\ref{fig:annual}c). LLI is the dominant increment in all strategies (11.12, 10.30 and 8.92\%), consistent with SEI-driven calendar aging in a battery that spends most of its time idle. \LifeOpt\ reduces LLI by keeping SOC low, and it also halves the smaller LAM increments: negative and positive LAM fall by 51.8\% and 50.4\% relative to \NoDeg\ (0.34 against 0.71\% and 0.58 against 1.17\%), reflecting lower current stress.

Thermal comfort is unchanged by aging awareness. The all-occupied comfort rate is 61.75\%, 61.75\% and 61.74\%, and the controllable rate is 93.69\%, 93.71\% and 93.69\%; occupied mean PPD is 27.17\% in all three runs. The gap between the two rates is passive: in the spring and autumn transition periods, when HVAC is off by design, all-occupied comfort is 37.58\% and 32.12\% while controllable comfort is 100\% and 89.23\%. Annual HVAC energy is 2,639, 2,642 and 2,668~kWh, so the SOH savings are not bought with comfort.

\begin{figure*}[tbp]
\vspace{-1cm}
\centering\includegraphics[width=0.9\textwidth]{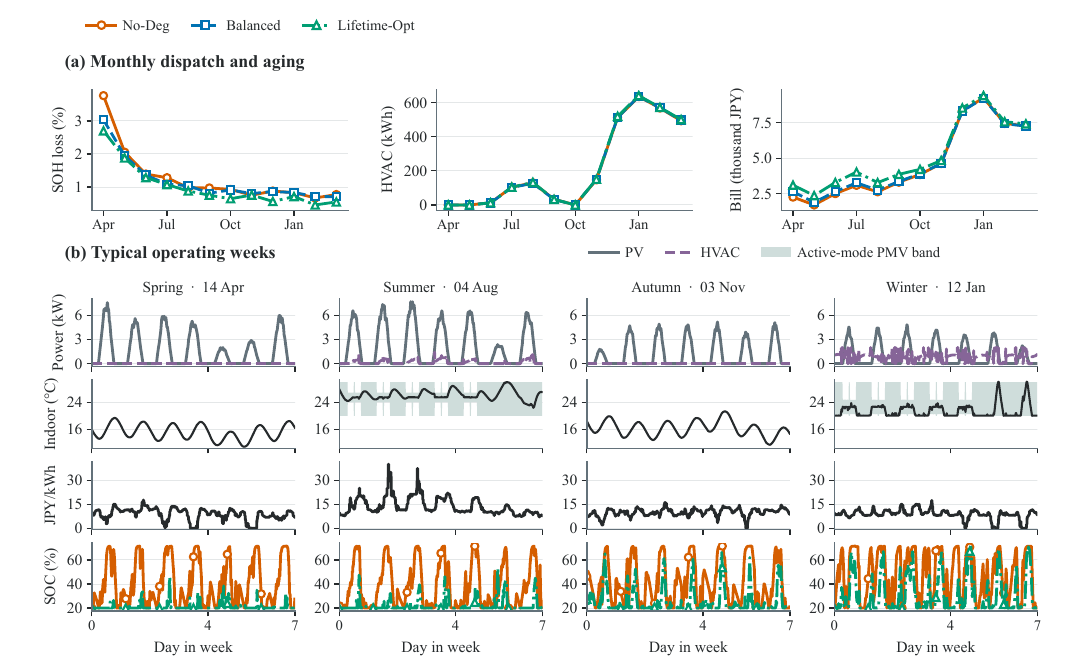}
\vspace{-0.5cm}
\caption{Seasonal operation, comfort and battery use. (a) Monthly SOH loss, HVAC energy and electricity bill.
(b) Four typical weeks starting 14 April, 4 August, 3 November and 12 January, at 15-min resolution. PV, HVAC, indoor temperature, comfort band (PMV) and tariff are shown for \NoDeg; the SOC panel compares \NoDeg\ with \LifeOpt. }
\label{fig:seasonal}
\end{figure*}

Seasonal behaviour reveals where the savings arise (Table~\ref{tab:annual}, Fig.~\ref{fig:seasonal}). Monthly loss is highest in the first month: April alone costs 3.76\% under \NoDeg, so spring carries the largest seasonal loss (6.59, 5.69 and 5.13\%) because it contains the fresh-cell period, when SEI growth is fastest. Aging-aware control saves most in absolute terms in that period (Fig.~\ref{fig:seasonal}a). In summer, high and volatile spot prices (Fig.~\ref{fig:seasonal}b) make arbitrage valuable: \NoDeg\ cycles the battery to high SOC daily, whereas \LifeOpt\ keeps it near the lower SOC bound and charges only briefly. The summer bill therefore rises from 8,258 to 10,624~JPY while summer loss falls only from 3.65 to 3.24\%; summer is the season in which battery protection is most expensive. Winter is dominated by heating (1,718--1,734~kWh of HVAC), and the strategies diverge: \LifeOpt\ cuts winter loss to 1.74\% against 2.38\% for \NoDeg, whereas \Bal\ loses slightly more than \NoDeg\ (2.41\%) at a slightly lower bill (24,998 against 25,058~JPY). This suggests that the \Bal\ weights are too weak in winter to override bill-driven dispatch, and that a season-dependent weight is a natural refinement. Over the full year, purchases are made at a slightly higher average price under \LifeOpt\ (10.80~JPY/kWh against 10.44~JPY/kWh for \NoDeg), the direct cost of forgone arbitrage.

\subsection{Sensitivity to PV forecast error and battery capacity}
\label{sec:res-sensitivity}
\begin{figure*}[tbp]
\vspace{-1cm}
\centering\includegraphics[width=0.9\textwidth]{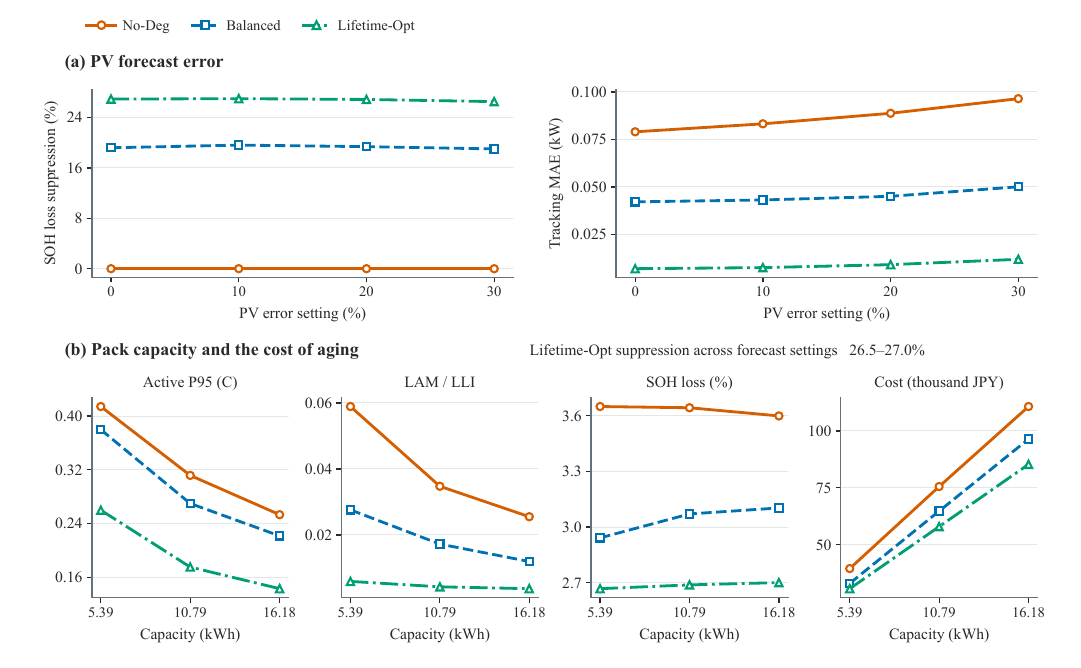}
\vspace{-0.5cm}
\caption{Effect of PV forecast error and battery size. (a) Reduction in SOH loss compared with \NoDeg, and the average gap between delivered and planned battery power (tracking MAE), for PV forecast errors of 0--30\%. (b) For 5.39, 10.79 and 16.18~kWh packs (100s3p, 100s6p and 100s9p): the C-rate exceeded only 5\% of the time in use, active-material loss divided by lithium-inventory loss, SOH loss, and bill plus battery wear cost at 250~USD/kWh.}
\label{fig:sensitivity}
\end{figure*}

Figure~\ref{fig:sensitivity} and Table~\ref{tab:sensitivity} (\ref{app:sensitivity}) report two sensitivity sweeps on the 30-day window, each compared with its own \NoDeg\ case at the same setting.

\paragraph{\textbf{PV forecast error}}
Only the PV forecast changes here. Forecast errors of 0--30\% (NRMSE up to 9.03\% of 10~kW) barely change the aging benefit: the relative reduction in SOH loss stays at 19.0--19.6\% for \Bal\ and 26.53--27.00\% for \LifeOpt\ (Fig.~\ref{fig:sensitivity}a). Worse forecasts make power tracking slightly worse (\NoDeg\ MAE 0.079 to 0.096~kW), but aging depends on how long the battery sits at high SOC, which the daily plan sets and forecast noise barely changes. Comfort stays at 97.86--97.98\%.

\paragraph{\textbf{Pack capacity}}
A bigger pack lowers cell stress but not aging. Tripling the pack cuts the \NoDeg\ 95th-percentile C-rate from 0.41 to 0.25 and the LAM/LLI ratio from 0.059 to 0.026 (Fig.~\ref{fig:sensitivity}b), yet SOH loss barely moves (3.65 to 3.60\%): calendar aging dominates, and each cell still rests at the same SOC. The electricity saved is far smaller than the extra depreciation: under \NoDeg, bill plus depreciation at 250~USD/kWh rises from 39,477 to 75,540 and 110,727~JPY. \LifeOpt\ is the cheapest strategy at every size. With fixed \Bal\ weights, SOH loss rises slightly with size (2.94--3.10\%), so weights should be retuned for each pack. Smarter control beats more hardware: at 150~USD/kWh, \LifeOpt\ saves 4,879~JPY against the 5.39-kWh \NoDeg\ case, whereas doubling the pack saves 711~JPY in electricity but costs 21,353~JPY in total.

\section{Discussion}
\label{sec:discussion}

\paragraph{\textbf{Why throughput penalties are not enough}}
In the calibrated model, building-battery aging is dominated by calendar LLI, which depends on SOC residence. A throughput penalty is blind to residence and can push the battery to idle at high charge, as T1 does; at a matched bill, the PIML-SR controller loses 0.71~pp less SOH (a 21.0\% relative reduction) while cycling more (Section~\ref{sec:res-pareto}). The pack-size sweep makes the same point from the hardware side: reducing the C-rate stress by adding parallel strings leaves aging almost unchanged, because SOC residence---not current---sets the loss.

\paragraph{\textbf{Open-loop accuracy and feedback}}
Weekly BMS feedback could mask a poor surrogate. Two results argue against this. Fully open loop, the frozen law tracks 321 days of measured aging to 1.30\% RMSE and +0.94\% at RPT14. In closed loop, the uncorrected weekly drift never exceeds 0.15\%, shows no systematic growth and is biased toward overestimating aging. Periodic feedback is therefore a realistic engineering safeguard, analogous to the periodic capacity recalibration a BMS performs, rather than a correction on which the method depends.

\paragraph{\textbf{Is the electricity cost worth it}}
Aging-aware dispatch raises the annual bill by 1.81\% (\Bal) or 9.97\% (\LifeOpt), and in summer the increase is larger. Once battery wear is priced as depreciation, however, the most aging-aware setting (P6, used as \LifeOpt) has the lowest bill plus depreciation of all PIML-SR settings at every battery price from 150 to 600~USD/kWh (Section~\ref{sec:res-pareto}), and \LifeOpt\ remains the cheapest strategy at every pack size (Section~\ref{sec:res-sensitivity}). The comparison of software and hardware levers is also informative: changing the dispatch weights is cheaper than buying a larger pack, which reduces stress but not aging.

\section{Conclusions}
\label{sec:conclusions}

In this paper, we proposed a physics-informed symbolic regression battery model for multi-timescale building energy management system.
The model accounts for aging both at rest and during cycling, and supports both 15-min planning and 1-s power tracking.
The 30-day case study showed that, under degradation-aware planning, the battery spent less time at high SOC than under the throughput-penalty strategy, despite higher charge throughput. At a matched electricity bill, the degradation-aware controller lost 0.71~pp less SOH than the throughput-penalty controller, a 21.0\% relative reduction.
In the year-long simulation, SOH loss fell from 15.28\% without degradation awareness (\NoDeg) to 12.26\% under \LifeOpt, 3.01~pp less or a relative reduction of 19.7\%. The annual electricity bill rose by 9.97\%, with little change in thermal comfort.

\section*{Acknowledgement}
This work was supported by JSPS KAKENHI Grant Number 24K20901.

\bibliographystyle{elsarticle-num}
\bibliography{references}

\clearpage
\appendix
\renewcommand{\theHtable}{\Alph{section}.\arabic{table}}
\section{Annual and seasonal results}
\label{app:annual}
\setcounter{table}{0}
Table~\ref{tab:annual} lists the full-year and seasonal values discussed in Section~\ref{sec:res-year}.

\begin{table}[!h]
\caption{Results for the full year (FY2025) and for each season under the three strategies. }
\label{tab:annual}
\centering
\adjustbox{max width=\columnwidth}{\begingroup
\small
\setlength{\tabcolsep}{3pt}
\begin{tabular}{@{}lllrrr@{}}
\toprule
Period & Quantity & Unit & No-Deg & Balanced & Lifetime-Opt \\
\midrule
Year & Final SOH & \% & 84.72 & 85.88 & 87.74 \\
Year & SOH loss & \% & 15.28 & 14.12 & 12.26 \\
Year & Bill & JPY & 56400 & 57420 & 62020 \\
Year & HVAC & kWh & 2639 & 2642 & 2668 \\
Year & Occupied comfort & \% & 61.75 & 61.75 & 61.74 \\
Year & Controllable comfort & \% & 93.69 & 93.71 & 93.69 \\
Year & Cell throughput & Ah & 4351 & 3628 & 2270 \\
Year & LLI increase & \% & 11.12 & 10.30 & 8.92 \\
Year & Negative LAM increase & \% & 0.71 & 0.58 & 0.34 \\
Year & Positive LAM increase & \% & 1.17 & 1.04 & 0.58 \\
Spring & SOH loss & \% & 6.59 & 5.69 & 5.13 \\
Spring & Bill & JPY & 11270 & 11810 & 12920 \\
Spring & HVAC & kWh & 494.1 & 497.7 & 500.9 \\
Spring & Occupied comfort & \% & 37.58 & 37.58 & 37.58 \\
Spring & Controllable comfort & \% & 100.0 & 100.0 & 100.0 \\
Summer & SOH loss & \% & 3.65 & 3.49 & 3.24 \\
Summer & Bill & JPY & 8258 & 8698 & 10620 \\
Summer & HVAC & kWh & 246.6 & 241.8 & 249.4 \\
Summer & Occupied comfort & \% & 77.69 & 77.69 & 77.65 \\
Summer & Controllable comfort & \% & 85.42 & 85.50 & 85.38 \\
Autumn & SOH loss & \% & 2.66 & 2.53 & 2.16 \\
Autumn & Bill & JPY & 11810 & 11910 & 12940 \\
Autumn & HVAC & kWh & 180.5 & 181.9 & 183.4 \\
Autumn & Occupied comfort & \% & 32.12 & 32.12 & 32.12 \\
Autumn & Controllable comfort & \% & 89.23 & 89.23 & 89.27 \\
Winter & SOH loss & \% & 2.38 & 2.41 & 1.74 \\
Winter & Bill & JPY & 25060 & 25000 & 25540 \\
Winter & HVAC & kWh & 1718 & 1721 & 1734 \\
Winter & Occupied comfort & \% & 100.0 & 100.0 & 100.0 \\
Winter & Controllable comfort & \% & 100.0 & 100.0 & 100.0 \\
\bottomrule
\end{tabular}
\endgroup
}
\end{table}

\newpage
\section{Sensitivity results}
\label{app:sensitivity}
\setcounter{table}{0}
Table~\ref{tab:sensitivity} lists the PV forecast-error and pack-size results discussed in Section~\ref{sec:res-sensitivity}.
\begin{table}[!h]
\caption{Effect of PV forecast error (top) and battery size (bottom) over 30 days. }
\label{tab:sensitivity}
\centering
\adjustbox{max width=\columnwidth}{\begingroup
\small
\setlength{\tabcolsep}{3pt}
\begin{tabular}{@{}lrllrrr@{}}
\toprule
Sweep & Setting & Quantity & Unit & No-Deg & Balanced & Lifetime-Opt \\
\midrule
\% PV error & 0 & SOH suppression & \% & 0 & 19.20 & 26.94 \\
\% PV error & 0 & Tracking MAE & kW & 0.079 & 0.042 & 0.0070 \\
\% PV error & 0 & Occupied comfort & \% & 97.98 & 97.98 & 97.98 \\
\% PV error & 0 & Controllable comfort & \% & 97.98 & 97.98 & 97.98 \\
\% PV error & 10 & SOH suppression & \% & 0 & 19.63 & 27.00 \\
\% PV error & 10 & Tracking MAE & kW & 0.083 & 0.043 & 0.0076 \\
\% PV error & 10 & Occupied comfort & \% & 97.98 & 97.98 & 97.98 \\
\% PV error & 10 & Controllable comfort & \% & 97.98 & 97.98 & 97.98 \\
\% PV error & 20 & SOH suppression & \% & 0 & 19.38 & 26.88 \\
\% PV error & 20 & Tracking MAE & kW & 0.089 & 0.045 & 0.0091 \\
\% PV error & 20 & Occupied comfort & \% & 97.98 & 97.98 & 97.86 \\
\% PV error & 20 & Controllable comfort & \% & 97.98 & 97.98 & 97.86 \\
\% PV error & 30 & SOH suppression & \% & 0 & 19.02 & 26.53 \\
\% PV error & 30 & Tracking MAE & kW & 0.096 & 0.050 & 0.012 \\
\% PV error & 30 & Occupied comfort & \% & 97.98 & 97.98 & 97.98 \\
\% PV error & 30 & Controllable comfort & \% & 97.98 & 97.98 & 97.98 \\
kWh pack & 5.39 & SOH loss & \% & 3.65 & 2.94 & 2.67 \\
kWh pack & 5.39 & Active P95 rate & C & 0.41 & 0.38 & 0.26 \\
kWh pack & 5.39 & LAM / LLI & ratio & 0.059 & 0.028 & 0.0059 \\
kWh pack & 5.39 & Bill & JPY & 2570 & 3200 & 3643 \\
kWh pack & 5.39 & Total cost @ 250 & JPY & 39480 & 32950 & 30630 \\
kWh pack & 10.79 & SOH loss & \% & 3.64 & 3.07 & 2.69 \\
kWh pack & 10.79 & Active P95 rate & C & 0.31 & 0.27 & 0.18 \\
kWh pack & 10.79 & LAM / LLI & ratio & 0.035 & 0.017 & 0.0043 \\
kWh pack & 10.79 & Bill & JPY & 1859 & 2636 & 3534 \\
kWh pack & 10.79 & Total cost @ 250 & JPY & 75540 & 64750 & 57920 \\
kWh pack & 16.18 & SOH loss & \% & 3.60 & 3.10 & 2.70 \\
kWh pack & 16.18 & Active P95 rate & C & 0.25 & 0.22 & 0.14 \\
kWh pack & 16.18 & LAM / LLI & ratio & 0.026 & 0.012 & 0.0037 \\
kWh pack & 16.18 & Bill & JPY & 1539 & 2274 & 3353 \\
kWh pack & 16.18 & Total cost @ 250 & JPY & 110700 & 96430 & 85310 \\
\bottomrule
\end{tabular}
\endgroup
}
\end{table}

\end{document}